\documentclass[letter]{aa}  
\usepackage{graphicx}
\usepackage{natbib}
\bibpunct{(}{)}{;}{a}{}{,} 
\usepackage{booktabs}
\usepackage{multicol}
\usepackage{graphicx}
\usepackage{fancyhdr}
\usepackage[colorlinks=true,linkcolor=blue,citecolor=blue]{hyperref}
\usepackage{amsmath}	
\usepackage{amssymb}	
\usepackage[inter-unit-product=\cdot]{siunitx}
\usepackage{enumerate}
\usepackage{multirow}
\usepackage{mathtools}
\usepackage{comment}
\usepackage{longtable}
\usepackage{tabularx}
\usepackage{xcolor} 
\usepackage{ulem} 
\usepackage{comment}
\usepackage{cuted}
\usepackage{physics}
\usepackage{orcidlink}

\newcommand{\Msun}{\,\mathrm{M}_\odot}

\newcommand{\Gaia}{{\it Gaia}}
\newcommand{\porb}{P_{\rm orb}}
\newcommand{\mstar}{M_*}
\newcommand{\mbh}{M_\textsc{bh}}

\begin{document} 

\title{Are dormant and gravitational-wave black holes \\ two distinct populations?}

\author{
    Stefano~{Rinaldi}\inst{1,2}\thanks{E-mail: stefano.rinaldi@uni-heidelberg.de}\orcidlink{0000-0001-5799-4155}
    \and
    Michela~{Mapelli}\inst{1,2,3,4}\thanks{E-mail: mapelli@uni-heidelberg.de}\orcidlink{0000-0001-8799-2548}
    \and
    Daniel~{Mar\'in~Pina}\inst{1,2}\orcidlink{0000-0001-6482-1842}
    }
\institute{
    Universität Heidelberg, Zentrum für Astronomie (ZAH), Institut für Theoretische Astrophysik, Albert-Ueberle-Str. 2, 69120, Heidelberg, Germany
    \and
    Universität Heidelberg, Interdisziplinäres Zentrum für Wissenschaftliches Rechnen, Heidelberg, Germany
    \and
    Physics and Astronomy Department G. Galilei, University of Padova, Vicolo dell'Osservatorio 3, 35122, Padova, Italy
    \and
    INAF - Osservatorio Astronomico di Padova, Vicolo dell’Osservatorio 5, 35122, Padova, Italy
    }      
             
\authorrunning{S.~Rinaldi et al.}
\titlerunning{Are dormant and gravitational-wave black holes two distinct populations?}

\date{Received \today; accepted XXX}

\abstract{The fourth \Gaia{} data release has brought the number of astrometrically detected \Gaia{} dormant BHs to 25. Here, we reconstruct the properties of the \Gaia{} BH population with our hierarchical non-parametric inference method. We find no significant correlations between any of the four  parameters considered (BH mass $\mbh$, stellar companion mass $\mstar$, orbital period $\porb$, and eccentricity $e$), apart from a hint of an anti-correlation between $\porb$ and $\mstar$ and a complex interplay between $e$ and $\porb$. The \Gaia{} BH mass function peaks at 8.0$^{+3.3}_{-3.6}\, \Msun$ and drops above 38$^{+6}_{-5}\, \Msun$ (within the 90\% credible interval). These properties are compatible with the mass function of  primary BHs in gravitational-wave data, when inferred using the same approach. The main difference between \Gaia{} and LIGO-Virgo-KAGRA BHs is the lack of support for masses $>45\,\Msun$ in the \Gaia{} sample.
The  eccentricity distribution is consistent with a flat distribution, possibly indicating that a fraction of the \Gaia{} BHs are born with non-negligible natal kicks and/or in star clusters. Finally, repeating our analysis for BH mass and companion metallicity, we find indication of an anti-correlation between these two parameters.}


\maketitle
%

\section{Introduction}

The fourth \Gaia{} data release \citep[\Gaia{} DR4,][]{gaiaDR4} delivered a catalog of 26 dormant black holes (BHs) in binary systems with luminous stellar companions. These are X-ray quiescent systems and can be revealed by looking at the orbital motion of their stellar companion, as initially proposed by \citet{trimble1969}. Actually, Gaia DR4 also included a candidate coincident with an X-ray source, named BH10 \citep{evans2020}. 

Dormant BHs can be detected via spectroscopic measurements, astrometric constraints, or both. Most \Gaia{} systems are both astrometric and spectroscopic systems, with the exception of BH4, which is only a  spectroscopic candidate. Spectroscopic candidates include the first two sources in a globular cluster \citep{giesers2018}, as well as BH-OB star systems like HD~130298 in the Milky Way \citep{mahy2022}, VFTS243 and VFTS~812  in the Large Magellanic Cloud \citep{shenar2022,deshmukh2026}. Most astrometric candidates come from \Gaia{} with the exception of a BH candidate in $\omega$ Centauri reported by \citet{whitaker2026}. \Gaia{} DR4 will likely lead to more dormant BH detections than the original 26 systems in the catalog: the published systems are only the tip of the iceberg of what can be digged out of \Gaia{} data with follow-up studies \citep[e.g.,][]{janssens2026}.

The population unveiled by \Gaia{} is highly complementary to gravitational-wave sources observed by the LIGO-Virgo-KAGRA (LVK) collaboration \citep{abbottGW150914,abacGWTC5}. Unlike the LVK sources, the \Gaia{} BHs have low-mass companions, which will never become neutron stars or other BHs. Their orbital periods are generally too long to lead to a merger within a Hubble time. Most importantly, they are a Galactic population: \Gaia{} probes BH systems up to a few kpc from the Sun, whereas LVK currently has an instrumental horizon of several Gpc for binary BH mergers \citep{LVKobscenarios}.  Moreover, \Gaia{} allows to straightforwardly probe the metallicity of a BH progenitor, as it can measure the metallicity of the companion star to the BH. Interestingly, the two most massive BHs in \Gaia{} DR4, BH3 and BH15, are both associated with low-metallicity companions \citep{gaiaDR4}, supporting the idea that the maximum BH mass is higher at lower metallicity because stellar winds are weaker \citep{woosley2002, mapelli2009, mapelli2010,belczynski2010}.

Before \Gaia{} DR4, the LVK data have allowed us to start drawing the mass function of stellar-origin BHs \citep{GWTC4pop,GWTC5pop}. This mass function shows clear structures: a peak at $\sim{10}$ M$_\odot$, a cliff at $\sim{35}$ M$_\odot$, and a long tail extending up to $\sim{100}$ M$_\odot$, which are of fundamental importance to understand the formation of BHs. Recent works have applied some of the parametric models used to interpret LVK data to the \Gaia{} BH dormant population \citep{vijaykumar2026,shariat2026}. The main finding of these works is that the \Gaia{} population has a primary mass peak at $\sim{8-9}$ M$_\odot$, which might be lower than the main LVK peak at $\sim{10}$ M$_\odot$. 

Here, we apply our Bayesian non-parametric analysis \citep{rinaldi:2022:hdpgmm} to the properties of \Gaia{} BHs (masses, orbital period, and eccentricity), and compare our results to gravitational-wave data. We show that, when minimal assumptions are made, the mass function of \Gaia{} BHs is compatible with the primary BH mass function obtained from gravitational waves.

\section{Methods}\label{sec:methods}

We investigate the joint four-dimensional distribution of the  orbital period $\log_{10} (\porb)$, stellar companion mass $\mstar$, BH mass $\mbh$ and eccentricity $e$ -- collectively denoted with $\theta = \{\log(\porb), \mstar,\mbh,e\}$ -- using a Bayesian non-parametric method, a flexible model relying on minimal mathematical assumptions to approximate arbitrary probability distribution functions (PDF). In particular, we make use of (H)DPGMM \citep{rinaldi:2022:hdpgmm}, a hierarchical model based on the multivariate Gaussian mixture model which is known to be an over-complete set for probability densities $ p(\theta|\Lambda) = \sum_i \,{}w_i \,{}\mathcal{N}(\theta\,|\,\mu_i,\Sigma_i)$ \citep{nguyen:2020}.
Here, we denote with $\mathbf{w} = \{w_i\}_{i=1}^\infty$ the relative weights of the potentially infinite mixture components, with $\boldsymbol \mu = \{\mu_i\}_{i=1}^\infty$ and $\boldsymbol\Sigma = \{\Sigma_i\}_{i=1}^\infty$ the mean vector and covariance matrix respectively of each Gaussian distribution. We denote the hyper-parameters of our model with $\Lambda = \{\mathbf{w},\boldsymbol{\mu},\boldsymbol{\Sigma}\}$. 

To constrain the hyper-parameters $\Lambda$, we make use of the population likelihood for a flux-limited survey initially derived by \citet{loredo:2004} and \citet{mandel:2019}.
Denoting with $\mathbf{d} = \{d_i\}_{i=1}^{N}$ with $N = 25$ the \Gaia{} data relative to each BH\footnote{Since we only account for astrometric detections in our selection function, we excluded BH4 from our catalogue as it is outside the astrometric detectability window for \Gaia{} and was revealed only by spectroscopy.}, 
the population likelihood reads
\begin{equation}\label{eq:likelihood}
    p(\mathbf{d}|\Lambda) = \prod_{i=1}^N \frac{p(d_i)}{\xi(\Lambda)} \int \frac{p(\theta_i|d_i)}{\pi(\theta_i)}\,{}p(\theta_i|\Lambda)\,{}\dd\theta_i\,,
\end{equation}
where $p(\theta|\Lambda)$ is the astrophysical model -- (H)DPGMM, in this work -- $\pi(\theta)$ is the prior used to estimate the parameters of each binary system, $p(\theta|d)$ is the posterior distribution on the four parameters, and $\xi{}(\Lambda{})$ is the detectability fraction. We account for selection effects by means of injections, as detailed in Appendix~\ref{app:gaiamock}. The non-parametric inference is performed using \textsc{figaro}\footnote{Publicly available at \href{https://github.com/sterinaldi/FIGARO}{https://github.com/sterinaldi/FIGARO} and via \href{https://pypi.org/project/figaro/}{\texttt{pip}}.} \citep{rinaldi:2024:figaro}.

\begin{figure*}
    \centering
    \includegraphics[width=0.75\linewidth]{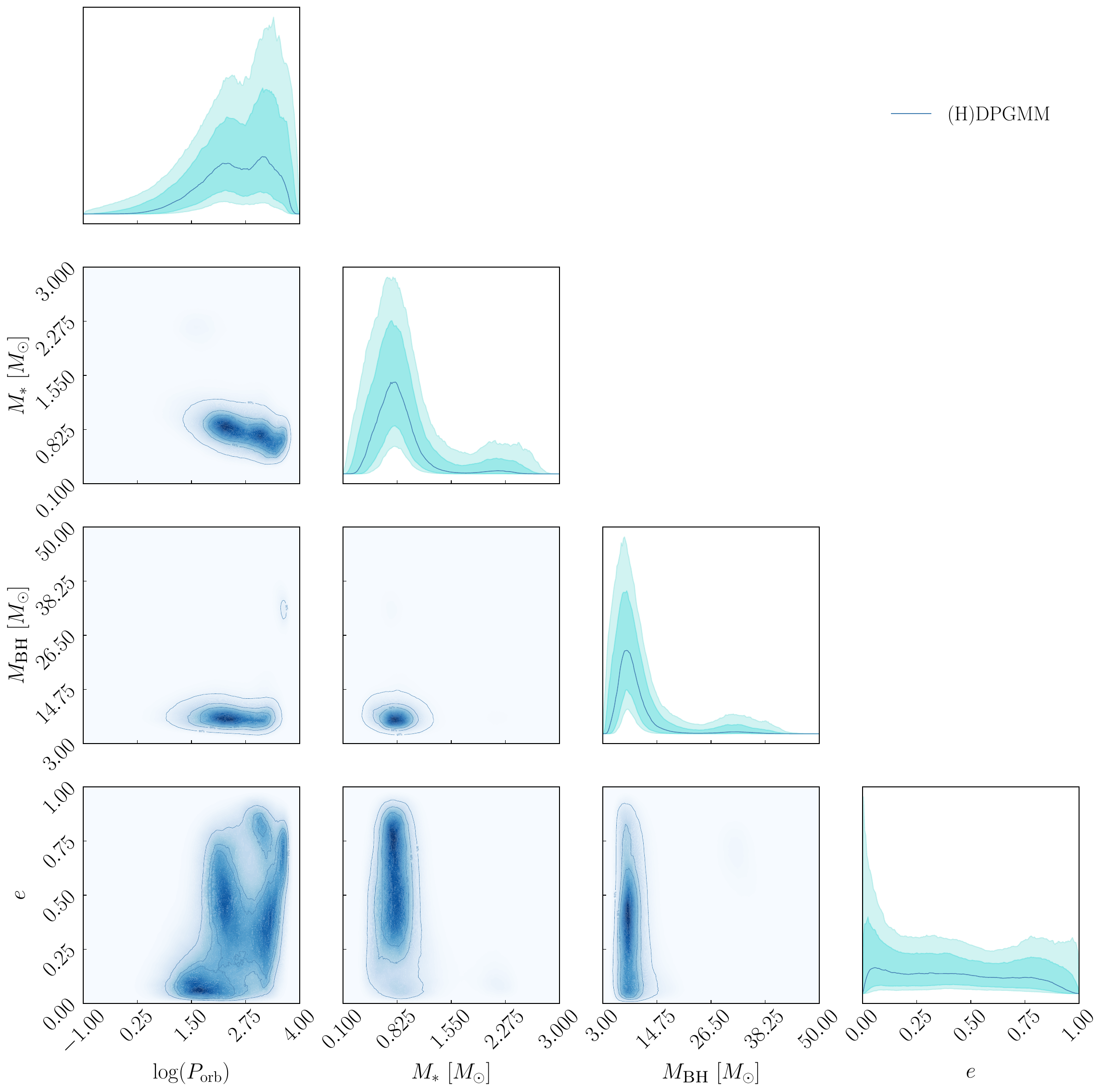}
    \caption{Joint four-dimensional distribution of orbital periods $\porb$, companion star mass $\mstar$, BH mass $\mbh$, and eccentricity $e$ inferred from the 25 astrometric \Gaia{} BHs.}
    \label{fig:fullpop}
\end{figure*}

\section{Results}\label{sec:results} 

Figure~\ref{fig:fullpop} shows the joint four-dimensional inference of the astrophysical dormant BH population reported by \Gaia{} DR4. We find no significant evidence for correlations among the binary parameters  $\theta = \{\log(\porb), \mstar,\mbh,e\}$, with only a marginal hint for a negative correlation between $\log(\porb)$ and $\mstar$ {and a more complex interplay between $\log(\porb)$ and $e$}.

The \textbf{eccentricity} distribution is consistent with a uniform distribution. However, this global uniform distribution originates from at least two possible subpopulations. The BH binaries with the shortest orbital periods ($\porb\lesssim{30}$ d) have predominantly near zero eccentricity, whereas the BH binaries with longer orbital periods display a wide range of possible eccentricities. We caution here about the small number statistics at low $\porb$.

The inferred \textbf{orbital period} distribution has support in the range between 5 and 4500 days, with a slow rise up to 100 days and a plateau ending in a sudden cutoff due to the lack of observations with a period significantly longer than the \Gaia{} DR4 baseline. Similarly, the cut-off at $P\sim{}5$~d is an effect of lack of observations (the only \Gaia{} BH with $P<10$ days, BH4, is excluded from our sample because it is a purely spectroscopic detection).

\begin{figure}
    \centering
    \includegraphics[width=0.8\columnwidth]{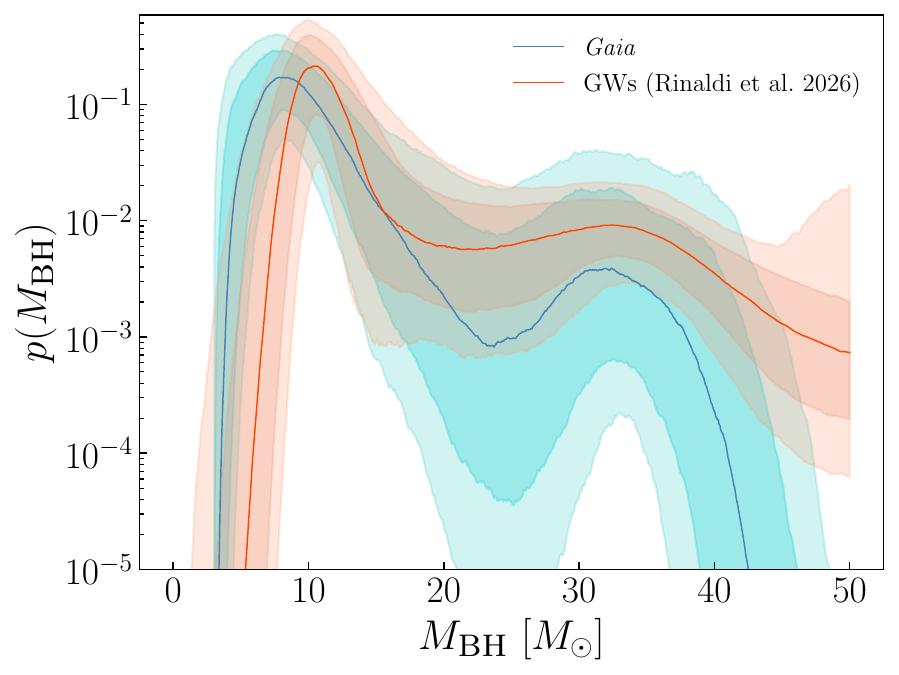}
    \caption{BH mass distribution of the \Gaia{} BHs (red) compared to the primary mass of LVK BHs (blue, from \citealt{rinaldi:2026}). Both mass functions are reconstructed using our non-parametric model \citep{rinaldi:2022:hdpgmm}.}
    \label{fig:mass_spectrum}
\end{figure}

\begin{figure}
    \centering
    \includegraphics[width=0.8\columnwidth]{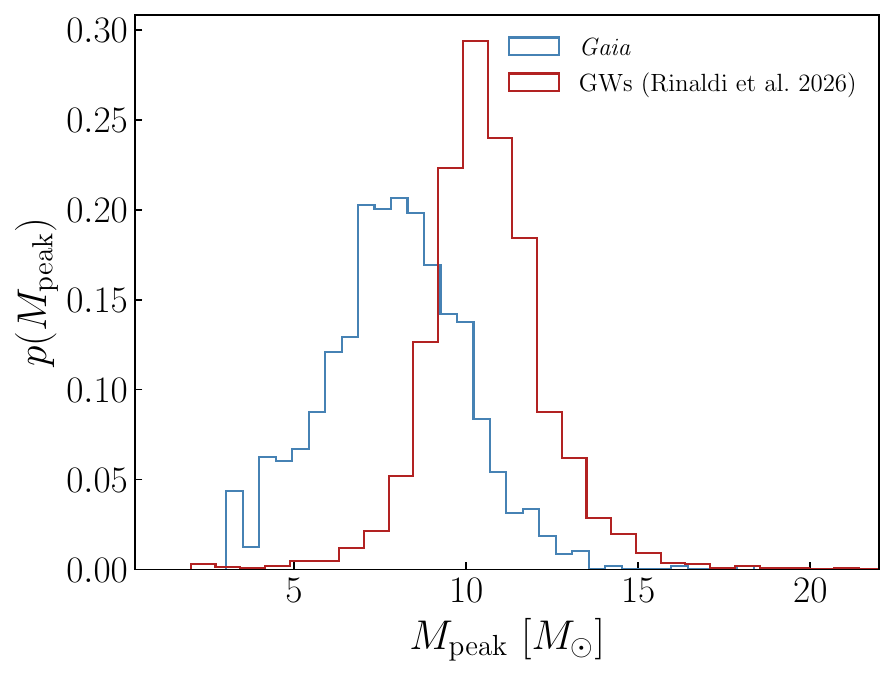}
    \caption{Posterior probability distribution of the peak of the BH mass function for \Gaia{} BHs and for the primary mass of binary BH mergers.}
    \label{fig:peak_position}
\end{figure}

The \Gaia{} \textbf{BH mass function} $p(M_{\rm BH})$ shows a clear peak at $M_{\rm peak} = 8.0^{+3.3}_{-3.6}\, \Msun$, a secondary feature at around $35\, \Msun$, similar to the two main structures of the LVK primary BH mass function \citep{GWTC4pop,GWTC5pop}, and a sharp cutoff at $38^{+6}_{-5}\,\Msun$.\footnote{All uncertainties are quoted as 90\% credible intervals.} Figure~\ref{fig:mass_spectrum} shows the marginalized  $\mbh$ distribution and compares it qualitatively with the primary BH mass function from the LVK sources, both estimated using the same non-parametric model. The two distributions are  consistent with each other up to $40\,\Msun$, with the exception of the thicker low-mass tail of the \Gaia{} BH mass function. Figure~\ref{fig:peak_position} shows the posterior probability distribution of the primary peak $M_{\rm peak}$ of the two mass functions. There is substantial overlap between the two distributions, indicating that we cannot confidently exclude that the position of the low-mass peak is the same for both \Gaia{} and LVK BHs.

The main difference between the mass function of the \Gaia{} and LVK BHs is the lack of support in the \Gaia{} data for BH masses $>40\,\Msun$. This might be an effect of low statistics, as only two \Gaia{} BHs have mass $>30\,\Msun$. For instance, also the early LVK population studies had no support for primary BH masses $>45\,\Msun$  \citep[e.g.,][]{GWTC1pop}. BHs with larger masses are usually interpreted as a signature of hierarchical mergers \citep{gerosa:2021,mapelli:2022} or (runaway) stellar collisions \citep{dicarlo2020}, because of the expected pair-instability mass gap \citep{spera2017,farmer:2020}.

\section{Discussion}

In this paper, we have conducted a hierarchical non-parametric analysis of the properties of the astrometric \Gaia{} BHs.
We find a concentration of systems with low-eccentricity and short orbital periods ($<100$ d), even if we exclude \Gaia{} BH4 from our sample. This is possibly an indication of circularization via tides and Roche-lobe mass transfer for short orbital period systems \citep{lopezoller2026b}. Overall, the intrinsic eccentricity distribution of the \Gaia{} BHs is nearly flat, consistently with the results of \citet{vijaykumar2026}. High BH binary eccentricities are difficult to obtain if BH natal kicks  are predominantly weak and if the initial binary-star eccentricity distribution is squeezed toward low values ($p(e)\propto{}e^{-0.45}$, \citealt{sana2012}). Hence, the large number of eccentric \Gaia{} BHs points toward (i) a flat initial distribution of orbital eccentricities at long values of $\porb$, (ii) a non-negligible population of BHs born  with large kicks
\citep{atri2019,nagarajan2025kick,shariat2026b,li2026,mapelli2026,dashwood-brown2026}, and/or (iii) a dynamical origin for a fraction of the \Gaia{} systems \citep{rastello2023,dicarlo2024,marin2024,marin2026b,vijaykumar2026}.

The orbital period distribution suggests a plateau at $\porb\sim{10^{2-3}}$ days. However, the lack of support for orbital periods $<10$ and $>10^4$~d is an effect of the lack of detections in these two regimes due to the \Gaia{} DR4 limits. 

We find that the \Gaia{} BH mass function is remarkably similar in shape to the LVK BH mass function. This result is in agreement the conclusions presented by \citet{vijaykumar2026} and \citet{shariat2026}, which adopt a parametrized method. 
Differently from their results, however, our completely non-parametric, data-driven approach does not rule out the overlap between the primary peak of the two mass functions. Our understanding is that the thicker low-mass tail of the \Gaia{} BH mass function affects significantly the location of the peak in a parametrized inference, potentially driving the findings of \citet{vijaykumar2026} and \citet{shariat2026}.

Finally, we have also run a second two-parameter analysis restricted to the metallicity of the stellar companion $[{\rm M}/{\rm H}]$ and the BH mass $M_{\rm BH}$, as shown in Appendix~\ref{app:met}. This analysis shows a clear anti-correlation between mass and metallicity, although driven by only two data points (BH3 and BH15).However, due to the large uncertainties associated with the metallicity, we recommend caution while interpreting this result.

\section{Summary}
\label{sec:summary}

Using our hierarchical non-parametric inference framework, we have obtained a population-level view of the astrometrically detected \Gaia{} BHs. The four parameters we investigate (BH mass $\mbh$, stellar companion mass $\mstar$, orbital period $\porb$, and eccentricity $e$) show no statistically significant correlations overall. We identify only a possible anti-correlation between orbital period and companion mass, together with a more complex relationship between eccentricity and orbital period.

The inferred \Gaia{} BH mass function reaches its maximum at 8.0$^{+3.3}_{-3.6}\, \Msun$ followed by a steep decline above 38$^{+6}_{-5}\, \Msun$. Its overall shape is consistent with that of the primary BH mass distribution inferred from gravitational-wave observations using the same methodology. However, the \Gaia{} sample provides no support for BH masses above $45\,\Msun$, unlike the LVK population. This difference could simply reflect the limited size of the \Gaia{} sample, but it might also suggest that it does not contain products of hierarchical BH mergers or stellar collisions.

The eccentricity distribution shows no significant departure from flatness. This could be consistent with a fraction of the \Gaia{} BHs receiving non-negligible natal kicks at birth and/or forming in star clusters. We also report a possible anti-correlation between BH mass and companion metallicity. This anti-correlation provides the first indirect observational indication that the maximum mass of stellar-origin BHs may increase towards lower metallicities, as expected from the weaker mass loss experienced by their progenitors through stellar winds. Overall, our findings point to a broad compatibility between the intrinsic properties of the \Gaia{} and LVK BH populations.

\begin{acknowledgements}
We acknowledge support from the Deutsche Forschungsgemeinschaft (DFG, German Research Foundation) through project number 546850815 (acronym: DoBlack; PI: M.~Mapelli) and under Germany's Excellence Strategy EXC 2181/1 - 390900948 (the Heidelberg STRUCTURES Excellence Cluster). 
MM acknowledges support from the European Research Council for the ERC Advanced grant IMBLACK, under contract no. 101197608. 
SR acknowledges support from the Deut\-sche For\-schungs\-ge\-mein\-schaft (DFG, German Research Foundation) – project number 546677095.  
\end{acknowledgements}

\bibliographystyle{aa} 
\bibliography{bibliography}

\appendix
\section{Selection effects}\label{app:gaiamock}

Here, we provide some additional details about our Bayesian inference method and the inclusion of selection effects. In Equation~\ref{eq:likelihood}, $\xi(\Lambda) = \int p_{\rm det}(\theta)\,{}p(\theta|\Lambda)\,{}\dd \theta\,,$ is the detectability fraction, i.e. the total number of events that are detectable by \Gaia{} given a certain set of population parameters $\Lambda$. In the definition of $\xi(\Lambda)$, $p_{\rm det}(\theta)$ is the detection probability for each binary system $\theta$.
$\xi(\Lambda)$ can be estimated via Monte Carlo sum \citep{essick:2025} making use of a set of simulated signals:
\begin{equation}
    \xi(\Lambda) \simeq \frac{1}{N_\mathrm{sim}}\sum_j^{N_\mathrm{found}} \left.\frac{p(\theta_j|\Lambda)}{p_\mathrm{sim}(\theta_j)}\right\vert_{\theta \sim p_\mathrm{sim}(\theta)}\,.
\end{equation}

We account for selection effects by means of simulated injections. Specifically, we generated $N_{\rm sim} = 10^7$ mock binary systems with parameters randomly drawn from a uniform distribution $p_{\rm sim}(\theta) = \mathcal{U}(\theta)$ with limits $10\,\mathrm{d} \leq P_\mathrm{orb}\leq 5000 \,\mathrm{d}$, $0\leq e \leq 1$, $5\, \Msun\leq \mbh \leq 150\, \Msun$, and $0.1\, \Msun\leq \mstar \leq 10\,\Msun$; and for each of it we evaluate its detection probability using \textsc{gaiamock} \citep{gaiamock}. This code simulates both \Gaia{} astrometry and the data analysis pipeline, using a simplified version of the sequence of astrometric models adopted in the third \Gaia{} data release (DR3). A source is considered detected when it has an orbital solution that satisfies the DR3 quality criteria. The resulting mock catalog is therefore analogous to the DR3 astrometric orbit catalog, but with the longer time baseline of DR4. As \textsc{gaiamock} adopts the DR3 epoch uncertainties and quality cuts, the obtained probabilities are conservative. For each simulated dormant BH, we calculate the companion's absolute $G$-band magnitude from its luminosity and effective temperature as in \cite{marin2026, marin2026a}, using the same bolometric corrections as \citet{Flower1996}, as revised by \citet{Torres2010}, and the color transformations provided by \citet{Jordi2010}.

We then generate 300 Monte Carlo realizations of each binary system, drawing their spatial positions from an exponential Galactic disk characterized by a scale height of 300 pc and a scale length of 2.5 kpc, and restricting the systems to within 1 kpc of the Sun. Orbital phases and orientations are randomly sampled, with inclinations assumed to be isotropically distributed. The detection probability, $p_{\rm det}(\theta)$, is estimated as the fraction of realizations in which the system is detected.

\section{The mass-metallicity relation}\label{app:met}
\begin{figure}
    \centering
    \includegraphics[width=0.9\columnwidth]{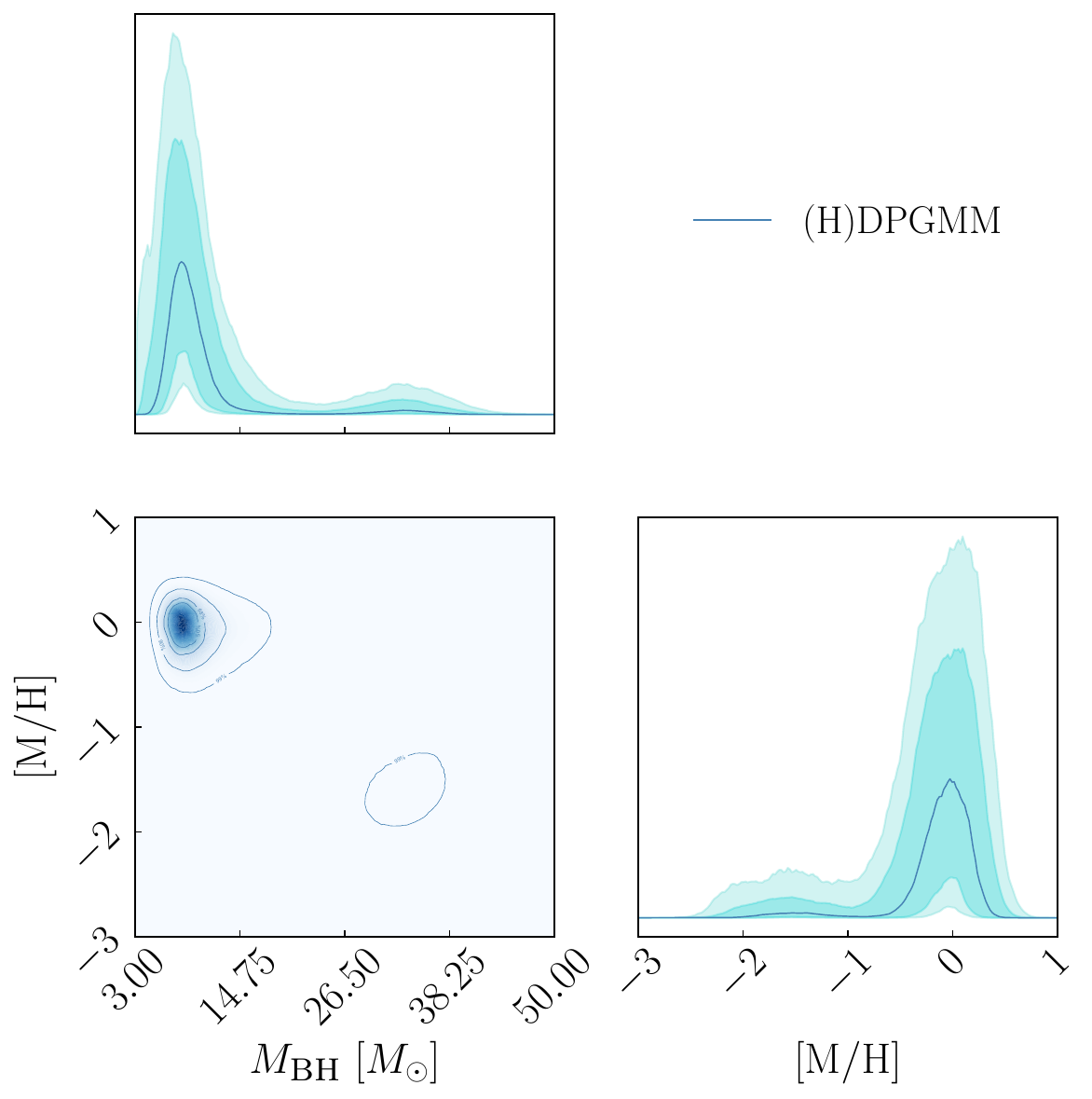}
    \caption{Two-dimensional distribution of stellar-companion metallicity $[{\rm M/H}]$ and BH mass $M_{\rm BH}$.}
    \label{fig:metallicity}
\end{figure}

Here, we present a separate Bayesian inference analysis run on only three parameters $\theta{}$, i.e. the stellar-companion metallicity $[{\rm M/H}]$ and BH mass $M_{\rm BH}$ together with the orbital period $\porb$, needed to account for selection effects. We do not include the metallicity in our main analysis because three out of the 25 systems considered here have no metallicity measurement. Moreover, the uncertainty on the metallicity measurement is not reported by the \Gaia{} collaboration directly, because it is presumably quite large and difficult to estimate. Finally, a joint five-parameter estimation would likely be not very informative here, considering the small sample size and the associated uncertainties. Following \cite{vijaykumar2026}, we assume that all the metallicity measurements are affected by the same uncertainty of 0.2 dex, typical of \Gaia{} XP spectra \citep{andrae2023,andrae2023b}. 

Figure~\ref{fig:metallicity} shows the presence of two distinct subpopulations. The main population is associated with the $\sim{8}$ M$_\odot$ peak and near solar metallicity, whereas the second population is centered at high masses ($M_{\rm BH}\sim{35}$ M$_\odot$) and low metallicity ($[{\rm M/H]}\sim{}-1.5$). The second population is supported by BH3 and BH15.

\end{document}